\documentclass[conference]{IEEEtran}
\IEEEoverridecommandlockouts

\usepackage{cite}
\usepackage{amsmath,amssymb,amsfonts,mathtools,amsthm}
\usepackage{bm}
\usepackage{algorithmic}
\usepackage{textcomp}
\usepackage{xcolor}
\usepackage{subfig}
\usepackage{bbm}
\usepackage{enumitem}
\usepackage{algorithmic}
\usepackage{multirow}
\usepackage{enumitem}
\usepackage{url} 
\setlist[enumerate]{topsep=0.5ex,itemsep=0ex,partopsep=1ex,parsep=0.5ex}
\usepackage{color}
\usepackage[linesnumbered,ruled,vlined]{algorithm2e}
\theoremstyle{definition}

\theoremstyle{assumption}

\theoremstyle{plain}
\newtheorem{thm}{Theorem}
\newtheorem*{thm*}{Theorem}

\def\BibTeX{{\rm B\kern-.05em{\sc i\kern-.025em b}\kern-.08em
    T\kern-.1667em\lower.7ex\hbox{E}\kern-.125emX}}
\begin{document}

\title{Patch-wise Sensor Network Localization via Robust Restoration of Euclidean Distance Matrices
\thanks{This work is supported in part by JSPS KAKENHI under Grant 26H02536.}
}

\author{
Reina Kaneko$^{1}$, Kenta Yanagiya$^{1}$, Junya Hara$^{1}$, Hiroshi Higashi$^{2}$, and Yuichi Tanaka$^{1}$\\
$^{1}$The University of Osaka, Osaka, Japan, 
$^{2}$Kansai University, Osaka, Japan\\
\{r.kaneko@sip., k.yanagiya@sip., j.hara@, ytanaka@\}comm.eng.osaka-u.ac.jp, hgshrs@kansai-u.ac.jp
}

\maketitle

\begin{abstract}
This paper presents a sensor network localization (SNL) method based on simultaneous completion and denoising of Euclidean distance matrices (EDMs). SNL is a fundamental task in wireless sensor networks (WSNs) that estimates absolute sensor coordinates from available measurements. Many existing SNL methods rely on simplifying assumptions, such as the complete availability of range measurements; however, such assumptions are often impractical for real-world WSNs. In this paper, we propose an SNL method named \textit{LAPUTA}, which performs patch-wise localization and registration through two rank-aware optimization steps based on truncated nuclear norm regularization (TNNR). Our method consists of four steps: 1) A communication graph is partitioned into overlapping patches using binary connectivity, and the corresponding local EDMs may contain noisy and missing entries. 2) In each patch, the localization step completes and denoises the local EDM by exploiting its intrinsic rank property, leading to a difference-of-convex optimization formulation. 3) The registration step estimates the orthogonal transformation and translation for each patch to align it with the global coordinate system while again exploiting the rank structure through TNNR. 4) We apply a global refinement over all estimated sensor coordinates. In experiments on synthetic and real-world network-derived data, our method achieves the lowest RMSEs in most settings and remains stable under severe degradation.

\end{abstract}

\section{Introduction}
\label{sec:introduction}

Wireless sensor networks (WSNs) provide a flexible and low-cost measurement infrastructure for a wide range of applications, including environmental monitoring, structural health monitoring, and smart cities \cite{arastehIotbasedSmartCities2016,noelStructuralHealthMonitoring2017,trigkaWirelessSensorNetworks2025}.
In a typical WSN, many small, low-power sensor nodes are scattered over a target region and continuously measure physical quantities such as temperature, atmospheric pressure, or pollutant concentration.

Many applications of WSNs require accurate sensor locations.
Unfortunately, installing a global positioning system (GPS) or its equivalent on every sensor is impractical in large-scale WSNs since GPS modules are relatively expensive and require high power consumption.
Therefore, we need to estimate sensor locations from measurements: \textit{Sensor network localization} (SNL) is a crucial challenge in WSNs \cite{maoWirelessSensorNetwork2007}.

In SNL, we typically assume that several \textit{anchor nodes} are available, whose absolute locations are known via their installed GPS.
We can also utilize relative distances among sensors because each sensor can estimate its relative distances to neighboring nodes by using received-signal strengths or time-of-arrival measurements \cite{geziciSurveyWirelessPosition2008}.
Therefore, SNL can be formulated as the problem of estimating absolute sensor locations by using the information of the anchor nodes and relative distances among all sensors.
Note that the relative distances are noisy and partially missing due to environmental noise, systematic calibration bias, fading, obstruction, or packet loss.

Existing SNL methods can be broadly classified into two categories.
\emph{Global methods} recover a single Euclidean distance matrix (EDM) over the entire network \cite{soaresSimpleFastConvex2015,zhouRobustEuclideanEmbedding2020}, and can handle missing distances by EDM completion.
\emph{Patch-wise methods} instead estimate local coordinates in small overlapping subgraphs and register them globally \cite{sanyalRegistrationbasedApproachSensor2017}, which is often more tractable for large networks.
However, they are not robust enough when the measurements are sparse or disconnected, and distances are also missing within individual patches.

Some global methods explicitly complete a whole EDM, whereas others estimate sensor coordinates directly without reconstructing missing distances.
PREEEDM \cite{zhouRobustEuclideanEmbedding2020} restores a rank-constrained global EDM. However, it relies on shortest-path completion which may introduce large errors and cannot handle disconnected components.
Since the restoration is performed on the entire EDM, such errors can propagate throughout the estimate.
A method in \cite{soaresSimpleFastConvex2015} is computationally efficient, but it does not explicitly reconstruct the missing EDM entries and may lose accuracy when the measurement graph is sparse.

Patch-wise methods are more tractable for large networks, but implicitly assume that intra-patch distances are densely observed.
SNLC \cite{sanyalRegistrationbasedApproachSensor2017} denoises each local EDM and registers the patches, but assumes that all entries in local EDMs are available: A patch becomes unreliable when entries, i.e., distances, are missing.

In this paper, we propose a patch-wise SNL method named \textit{LAPUTA}\footnote{\textbf{L}oc\textbf{A}lization via \textbf{P}atchwise EDM completion and denoising \textbf{U}sing \textbf{T}runc\textbf{A}ted nuclear norm regularization} for noisy and incomplete range measurements. LAPUTA constructs overlapping patches from binary communication connectivity without requiring all intra-patch distances to be observed. It then explicitly completes and denoises each incomplete local EDM before recovering the corresponding local coordinates, enabling patch-wise localization even when accurate range measurements are missing within the constructed patches. To exploit the known sensor dimension (e.g., 2-D or 3-D), LAPUTA uses truncated nuclear norm regularization (TNNR)~\cite{huFastAccurateMatrix2013} for local EDM restoration and further incorporates rank-aware regularization into global registration. This combines the tractability of patch-wise localization with the robustness of EDM completion to missing measurements.

Our method estimates sensor coordinates through the following four steps:
\begin{enumerate}
    \item Partitioning: The communication graph for the target WSN is partitioned into overlapping quasi-cliques (densely connected subgraphs).
    \item Localization: For each quasi-clique, a local EDM is restored, and relative local coordinates are estimated from the restored version.
    \item Registration: The estimated local coordinates are merged with the global coordinate system by using the anchor node information.
    \item Refinement: The global coordinates are refined to reduce the difference between the measured distances and the distances computed from the estimated coordinates.
\end{enumerate}
\begin{figure*}[tp]
\centering
\includegraphics[width=1.0\linewidth]{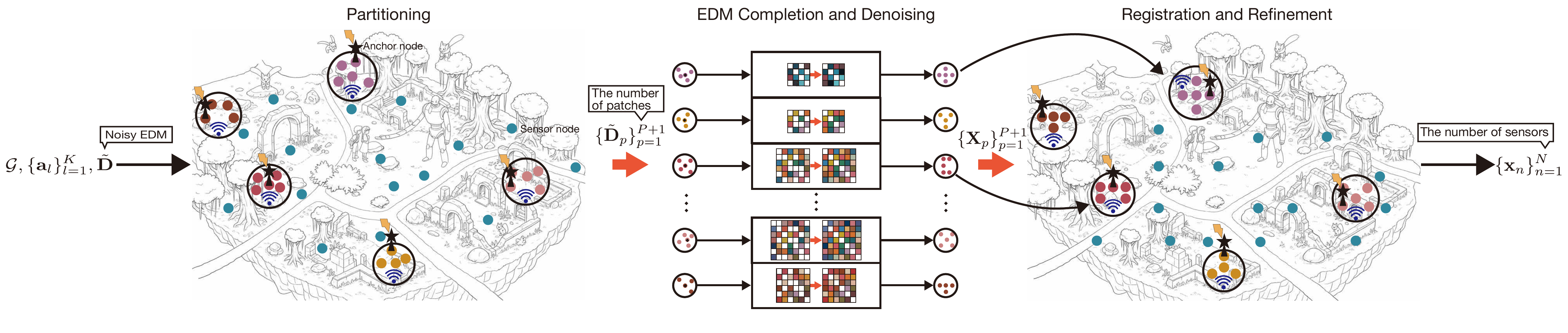}
\caption{Overview of our proposed method. First, we divide a communication graph into subgraphs. Second, in each subgraph, we complete and denoise the local EDM. Third, for each subgraph, we estimate the orthogonal transformations and translations. Finally, we apply a global refinement over all sensor coordinates.}
\label{fig:overview}
\end{figure*}
Although LAPUTA follows a standard patch-wise SNL pipeline, it differs from existing methods by two newly formulated rank-aware modules. The first is a local EDM restoration module that jointly completes and denoises the noisy and incomplete distance measurements within each connectivity-based patch. The second is a global registration module that promotes the rank-$d$ structure of the registration matrix while preserving the block-diagonal orthogonality constraints. Our main contributions are summarized as follows:

\begin{itemize}

    \item In the localization step, LAPUTA simultaneously completes and denoises local EDMs. We explicitly exploit the low-rank structure of the centered Gram matrix associated with points in a $d$-dimensional space and promote this structure using TNNR~\cite{huFastAccurateMatrix2013}.
    The resulting distance matrices are obtained by solving a difference-of-convex (DC) optimization problem \cite{hunterTutorialMMAlgorithms2004}.

    \item In the registration step, LAPUTA estimates the rigid transformations that align local patches into a common global coordinate system. The registration step also incorporates a rank-aware formulation to improve the stability of global alignment, and the resulting optimization problem is solved by ADMM \cite{boydDistributedOptimizationStatistical2011a}.
\end{itemize}

Experiments on synthetic and real-world network-derived data demonstrate that LAPUTA achieves the lowest RMSEs in most settings and remains stable under severe degradation. It is particularly effective when the distance measurements are heavily corrupted by noise and contain a substantial fraction of missing entries.

\textit{Notation: }
We use $\|\cdot\|$ for the Euclidean norm. $\|\cdot\|_F$ denotes for Frobenius norm, and $\|\cdot\|_*$ denotes for nuclear norm. 
$\circ$ denotes element-wise multiplication.

\section{LAPUTA}\label{sec:proposed}
In this section, 
we describe LAPUTA.
First, we introduce its overview and then the details of the partitioning, localization, and registration steps are shown.

\subsection{Overview}
The high-level illustration of LAPUTA is shown in Fig.~\ref{fig:overview}.
Suppose that we are given a communication graph $\mathcal{G}$, the noisy and incomplete observed distance matrix $\tilde{\mathbf{D}}\in\mathbb{R}^{N\times N}$ where $N$ is the number of sensors, and the known anchor coordinates $\{\mathbf{a}_l\}_{l=1}^{K}\in\mathbb{R}^d$ where $K$ is the number of anchors and $d$ is the coordinate dimension (typically $d=2$ or $3$).
Our goal is to estimate global coordinates of all sensor nodes, $\{\mathbf{x}_n\}_{n=1}^{N}\in\mathbb{R}^d$. Note that $K<N$.

LAPUTA follows a patch-wise SNL pipeline:
\begin{enumerate}
\item Partitioning:
The nodes of $\mathcal{G}$ are divided by overlapping patches
$\{\mathcal{C}_p\}_{p=1}^{P+1}$, where each $\mathcal{C}_p$ induces a quasi-clique in $\mathcal{G}$.

\item Localization:
Each noisy and incomplete local EDM $\widetilde{\mathbf D}_p$ is restored, and the local coordinates
$\mathbf{X}_p$ are obtained from the restored EDM by multidimensional scaling~\cite{borgModernMultidimensionalScaling2003}.

\item Registration:
The local coordinates
$\{\mathbf{X}_p\}_{p=1}^{P+1}$ are aligned into a common coordinate system
using the anchor information, yielding an initial estimate of the global sensor coordinates.

\item Refinement:
The refinement step adjusts distance inconsistencies and outputs
the final estimated sensor locations $\{\mathbf{x}_n\}_{n=1}^{N}$.
We use the existing refinement method in~\cite{sanyalRegistrationbasedApproachSensor2017,biswasSemidefiniteProgrammingBased2006}.

\end{enumerate}

In the following, we describe the partitioning, localization, and registration steps.
\subsection{Partitioning}\label{subsec:propartitioning}

First, from the communication graph $\mathcal{G}=(\mathcal{V},\mathcal{E})$, with node set $\mathcal{V}$ and edge set $\mathcal{E}$, we construct overlapping patches $\{\mathcal{C}_p\}_{p=1}^{P+1}$ by applying the clique-based partitioning method in~\cite{sanyalRegistrationbasedApproachSensor2017} to the binary adjacency matrix of $\mathcal{G}$, where an edge indicates that the corresponding nodes are within communication range. Each patch $\mathcal{C}_p\subseteq\mathcal{V}$ induces a quasi-clique, and the partitioning relies only on binary connectivity rather than observed pairwise distances.

The first $P$ patches may contain both sensor and anchor nodes and cover all nodes in $\mathcal{G}$. The additional patch $\mathcal{C}_{P+1}$ contains all $K$ anchors, i.e.,
$|\mathcal{C}_{P+1}|=K$, and provides the global reference for registration. Because the patches are constructed only from binary connectivity, all pairwise range measurements within a patch are not necessarily available. Therefore, the resulting local EDMs can contain missing entries, which are explicitly restored in the subsequent localization step.

\subsection{Localization with Completion and Denoising}\label{subsec:procompletion}
The localization step handles the missing range measurements that may remain within the connectivity-based patches. For each patch, we complete and denoise its noisy and incomplete local EDM and then recover the corresponding local coordinates by multidimensional scaling \cite{borgModernMultidimensionalScaling2003}.

For each patch $\mathcal{C}_p$, the EDM associated with the ground-truth coordinates is defined as follows:
\begin{equation}\label{eq:distance}
    [\mathbf{D}_p]_{ij} = \|\mathbf{x}_i - \mathbf{x}_j\|^2 \quad \text{for} \; i,j\in \mathcal{C}_p.
\end{equation}
Since we have noisy and incomplete measurements of $\mathbf{D}_p$, the observed local EDM is written as follows:
\begin{equation}
    \tilde{\mathbf{D}}_p = \bm{\Omega}\circ(\mathbf{D}_p + \mathbf{E}),
\end{equation}
where $\bm{\Omega}\in\{0,1\}^{|\mathcal{C}_p|\times |\mathcal{C}_p|}$ is the observation mask in which
$[\bm{\Omega}]_{ij} = 1$ if $[\tilde{\mathbf{D}}_p]_{ij}$ is available and $0$ otherwise (i.e., missing values),
and $\mathbf{E}$ denotes a measurement-error matrix.

We use the following theorem \cite{dokmanicEuclideanDistanceMatrices2015} for restoration of $\tilde{\mathbf{D}}_p$:
\begin{thm}[Rank of EDMs \cite{dokmanicEuclideanDistanceMatrices2015}]\label{thm:EDM}
An EDM in $\mathbb{R}^d$ may have rank up to $d+2$: It contains two additional rank-one components arising from translation and squared-norm terms.
Double-centering of $\mathbf{D}_p$ eliminates these components, that is, the centered Gram matrix
$\mathbf{G}=-\tfrac12\mathbf{J}\mathbf{D}_p\mathbf{J}$ has at most rank $d$ where $\mathbf{J} = \mathbf{I} - \frac{1}{|\mathcal{C}_p|}\mathbf{1}\mathbf{1}^\top$.
\end{thm}
\noindent
Based on Theorem \ref{thm:EDM}, we can consider the following optimization problem of the EDM completion:
\begin{equation}\label{eq:localizationpre}
    \min_{\mathbf{G}} \frac{\mu}{2}\|\bm{\Omega}\circ(\mathbf{D}_p(\mathbf{G}) - \tilde{\mathbf{D}}_p)\|_F^2 \;\;
    \text{s.t.}\;\mathbf{G} \succeq0,\ \operatorname{rank}(\mathbf{G})=d,
\end{equation}
where $\mathbf{G}$ denotes the centered Gram matrix associated with $\mathbf{D}_p$, i.e., $\mathbf{G}:=-\frac{1}{2}\mathbf{J}\mathbf{D}_p\mathbf{J}$, and $\mathbf{D}_p (\mathbf{G}) = \text{diag}(\mathbf{G})\mathbf{1}^\top + \mathbf{1}\text{diag}(\mathbf{G})^\top- 2\mathbf{G}$ where $\text{diag}(\mathbf{G})$ is the vector composed of the diagonal elements of $\mathbf{G}$. 
Note that \eqref{eq:localizationpre} is difficult to solve directly due to the nonconvex rank constraint.

\begin{table*}[t]
\centering
\caption{Dominant computational order of each method.}
\label{tab:complexity}
\begin{tabular}{c|c|c}
\hline
Method & SNL Approach & Computational order \\ \hline
LAPUTA & Patch-wise &
$O\!\left(
T_{\mathrm{loc}}\sum_{p=1}^{P+1}|\mathcal{C}_p|^3
+
T_{\mathrm{reg}}d^3(P+1)^3
+
T_{\mathrm{ref}}d(|\mathcal{E}_{ss}|+|\mathcal{E}_{sa}|)
\right)$
\\ \hline
SNLC \cite{sanyalRegistrationbasedApproachSensor2017} & Patch-wise &
$O\!\left(
\sum_{p=1}^{P+1}|\mathcal{C}_p|^3
+
T_{\mathrm{reg}}d^3(P+1)^3
+
T_{\mathrm{ref}}d(|\mathcal{E}_{ss}|+|\mathcal{E}_{sa}|)
\right)$
\\ \hline
SNLDR \cite{soaresSimpleFastConvex2015} & Global &
$O\!\left(
Td(|\mathcal{E}_{ss}|+|\mathcal{E}_{sa}|)
\right)$
\\ \hline
PREEEDM \cite{zhouRobustEuclideanEmbedding2020} & Global &
$O\!\left(
Td N^2
+
T_{\mathrm{ref}}d(|\mathcal{E}_{ss}|+|\mathcal{E}_{sa}|)
\right)$
\\ \hline
\end{tabular}
\end{table*}

The rank constraint in \eqref{eq:localizationpre} is nonconvex and difficult to handle directly.
We therefore relax the equality constraint to $\operatorname{rank}(\mathbf{G})\le d$ and replace it with truncated nuclear norm regularization (TNNR) \cite{huFastAccurateMatrix2013}, while retaining the PSD constraint through an indicator function:
\begin{equation}\label{eq:localization}
\begin{split}
    \min_{\mathbf{G}}\ 
    &\frac{\mu}{2}\|\bm{\Omega}\circ(\mathbf{D}_p (\mathbf{G}) - \tilde{\mathbf{D}}_p)\|_F^2 \\
    &+ \tau_1\underbrace{\left(\|\mathbf{G}\|_* - \sum_{i=1}^{d}\lambda_i(\mathbf{G})\right)}_{\text{TNNR}}
           + \iota_{\mathbf{G}\succeq0}(\mathbf{G}),
\end{split}
\end{equation}
where $\lambda_i(\mathbf{G})$ denotes the $i$th largest eigenvalue of $\mathbf{G}$, $\tau_1>0$ is a regularization parameter, and $\iota_{\mathbf{G}\succeq0}(\mathbf{G})$ is the indicator function of the PSD cone, which is zero if $\mathbf{G}\succeq0$ and $+\infty$ otherwise.

For PSD matrices, TNNR penalizes only the eigenvalues beyond the largest $d$, promoting the desired low-rank structure without penalizing the leading $d$ eigenvalues.
Since the embedding dimension $d$ is known in SNL, the truncation level can be specified directly, while the PSD constraint is explicitly enforced by the indicator function.

Although TNNR is nonconvex, its difference-of-convex (DC) structure allows \eqref{eq:localization} to be solved using a majorization--minimization (MM) algorithm \cite{hunterTutorialMMAlgorithms2004}.
Specifically, \eqref{eq:localization} can be rewritten as
\begin{equation}\label{eq:mm_form}
    \min_{\mathbf{G}}\ f(\mathbf{G}) + g(\mathbf{G}) - h(\mathbf{G}),
\end{equation}
where $f(\cdot)$ is differentiable and convex, and $g(\cdot)$ and $h(\cdot)$ are convex functions defined as follows:
\begin{align}
    f(\mathbf{G})
    &\coloneqq \frac{\mu}{2}\|\bm{\Omega}\circ(\mathbf{D}_p (\mathbf{G}) - \tilde{\mathbf{D}}_p)\|_F^2\\
    g(\mathbf{G})
    &\coloneqq \tau_1 \|\mathbf{G}\|_* + \iota_{\mathbf{G}\succeq0}(\mathbf{G}),\\
    h(\mathbf{G})
    &\coloneqq \tau_1 \sum_{i=1}^{d}\lambda_i(\mathbf{G}).
\end{align}
The MM algorithm iteratively minimizes a convex surrogate obtained by linearizing the concave term $-h(\mathbf{G})$\footnote{Due to space limitations, we omit the standard MM update, which follows directly from the DC formulation.}.

After obtaining $\mathbf{G}$, the restored EDM is calculated as $\widehat{\mathbf{D}}_p=\mathbf{D}_p(\mathbf{G})$. The local coordinates $\{\mathbf{X}_p\}_{p=1}^P$ are then obtained by applying multidimensional scaling to $\widehat{\mathbf{D}}_p$.

\subsection{Registration}\label{subsec:proregistration}
The estimated $\{\mathbf{X}_p\}_{p=1}^P$ overlap among the patches. We then register them in a global coordinate system.

Let $\mathbf{x}_{k\mid p} \in \mathbb{R}^{d}$ denote the local estimated coordinate of the $k$th node in $\mathcal{C}_p$.
It is related to the absolute coordinate $\mathbf{x}_k$ as follows:
\begin{equation}
    \mathbf{x}_k = \mathbf{O}_p\mathbf{x}_{k\mid p} + \mathbf{t}_p
\end{equation}
where $\mathbf{O}_p \in \mathbb{R}^{d \times d}$ and $\mathbf{t}_p \in \mathbb{R}^{d}$ are an orthogonal transformation matrix and a translation vector, respectively.
The registration problem corresponds to finding appropriate $\mathbf{O}_p$ and $\mathbf{t}_p$ for all $p$.

We solve the registration problem sequentially by first estimating the orthogonal transformations $\{\mathbf{O}_p\}$ and then calculating the translation vectors $\{\mathbf{t}_p\}$ and global node coordinates $\{\mathbf{x}_k\}$.
To begin with, we calculate the orthogonal matrix $\mathbf{O}_{P+1}$ for $\mathcal{C}_{P+1}$.
Since the coordinates of the anchor nodes are noise-free, $\mathbf{O}_{P+1}$ is easily obtained.

To estimate $\{\mathbf{O}_p\}$, we introduce their Gram matrix $\mathbf{Q}:=[\mathbf{O}_1,\ldots,\mathbf{O}_{P+1}]^\top[\mathbf{O}_1,\ldots,\mathbf{O}_{P+1}]$.
The ideal $\mathbf{Q}$ has rank $d$ and identity diagonal blocks due to the orthogonality of $\{\mathbf{O}_p\}$.
As in localization, we use TNNR to promote the rank-$d$ structure while enforcing the PSD and block-diagonal constraints through indicator functions.
Although both steps use TNNR, registration additionally involves block-diagonal constraints, unlike localization, which admits a spectral proximal MM update.
We therefore apply CCCP~\cite{yuilleConcaveConvexProcedureCCCP2001} to linearize the concave part of TNNR and solve the resulting convex subproblems by ADMM~\cite{boydDistributedOptimizationStatistical2011a}, which separates the spectral and block-diagonal constraints.
The registration problem is formulated as follows:
\begin{equation}\label{eq:registration}
\begin{split}
\min_{\mathbf{Q}} \;&\text{Tr}(\mathbf{CQ})+ \tau_2\left(\|\mathbf{Q}\|_* - \sum_{i=1}^d \lambda_i(\mathbf{Q})\right) 
\\&+ \iota_{\mathbf{Q} \succeq 0}(\mathbf{Q}) + 
\iota_{\widehat{\mathbf{Q}} = \mathbf{I}_d}(\mathbf{Q}),
\end{split}
\end{equation}
where $\mathbf{C}$ is a matrix including the local coordinates introduced in \cite{sanyalRegistrationbasedApproachSensor2017}\footnote{We omit the details due to limitation of space: They will be described in the full version.}, $\tau_2 >0$ is a parameter and
$\widehat{\mathbf Q}=\mathbf I_d$ denotes the constraint that every $d\times d$ diagonal block of $\mathbf Q$ equals $\mathbf I_d$.
While our formulation is related to those in~\cite{sanyalRegistrationbasedApproachSensor2017,chaudhuryLargeScaleSensorNetwork2015}, we explicitly impose the block-diagonal orthogonality constraints but promote the rank-$d$ structure through TNNR rather than enforcing it as a hard rank constraint.

At the $k$th iteration, CCCP linearizes the concave term $-\sum_{i=1}^{d}\lambda_i(\mathbf{Q})$ at the current iterate $\mathbf{Q}^{(k)}$. The next iterate $\mathbf{Q}^{(k+1)}$ is obtained by solving the following convex subproblem:
\begin{equation}\label{eq:CCCP}
\begin{split}
    \min_{\mathbf{Q}^{(k+1)}}\! &\text{Tr}(\mathbf{C}\mathbf{Q}^{(k+1)})\!+ \!\tau_2(\|\mathbf{Q}^{(k+1)}\|_* \!- \!\text{tr}((\mathbf{U}_d^{(k)})^\top \mathbf{Q}^{(k+1)}\mathbf{U}_d^{(k)})) 
\\&+ \iota_{\mathbf{Q}^{(k+1)} \succeq 0}(\mathbf{Q}^{(k+1)}) + 
\iota_{\widehat{\mathbf{Q}}^{(k+1)} = \mathbf{I}_d}(\mathbf{Q}^{(k+1)}),
\end{split}
\end{equation}
where $\mathbf{U}_d^{(k)}\in\mathbb{R}^{d(P+1)\times d}$ contains the eigenvectors associated with the $d$ largest eigenvalues of $\mathbf{Q}^{(k)}$ and is fixed while solving \eqref{eq:CCCP}. The initial value is set to $\mathbf{Q}^{(0)}=(\mathbf{O}^{(0)})^\top\mathbf{O}^{(0)}$, where $\mathbf{O}^{(0)}=[\mathbf{I}_d,\ldots,\mathbf{I}_d]$.

After $T_{\mathrm{reg}}$ iterations, $\mathbf{Q}^{(T_{\mathrm{reg}})}$ is used to compute $\mathbf{O} = [\mathbf{O}_1,\ldots,\mathbf{O}_{P+1}]$ with the rounding method in \cite{chaudhuryGlobalRegistrationMultiple2015}.
By using $\{\mathbf{O}_p\}$, we obtain the estimated global coordinates $\{\mathbf{x}_n\}_{n=1}^N$ as well as $\{\mathbf{t}_p\}$ by using the same method in \cite{sanyalRegistrationbasedApproachSensor2017}.

\begin{figure*}[t]
    \centering
    \subfloat{\includegraphics[width = .2 \linewidth]{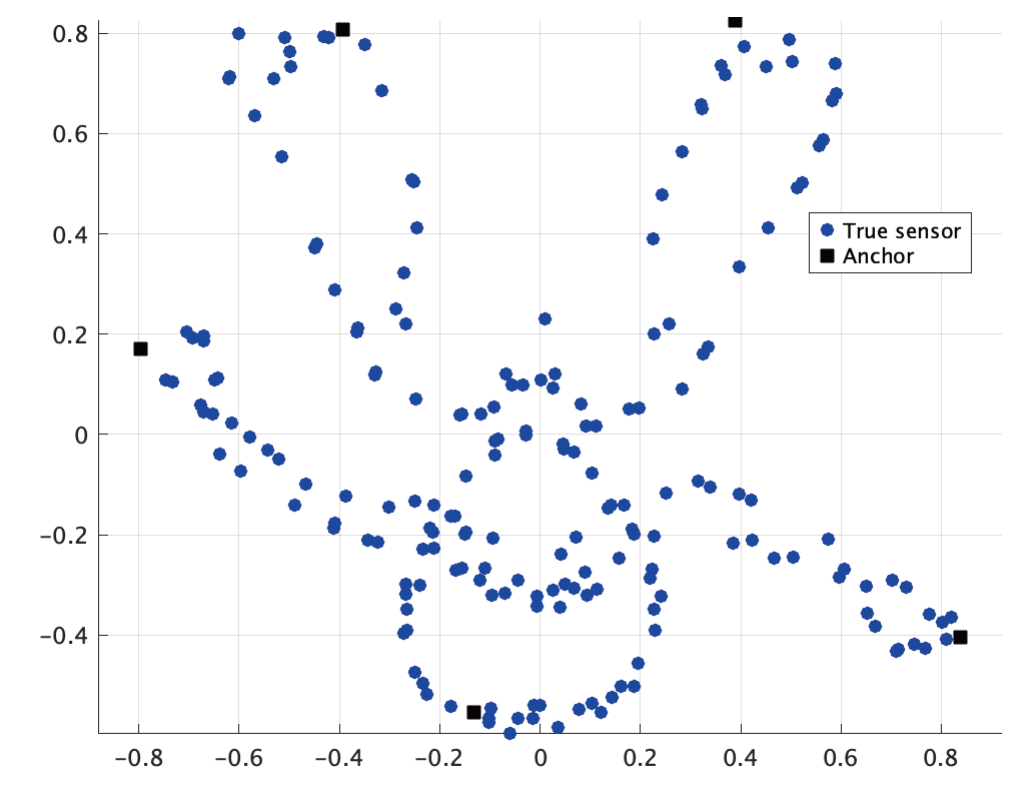}}
    \subfloat{\includegraphics[width = .2 \linewidth]{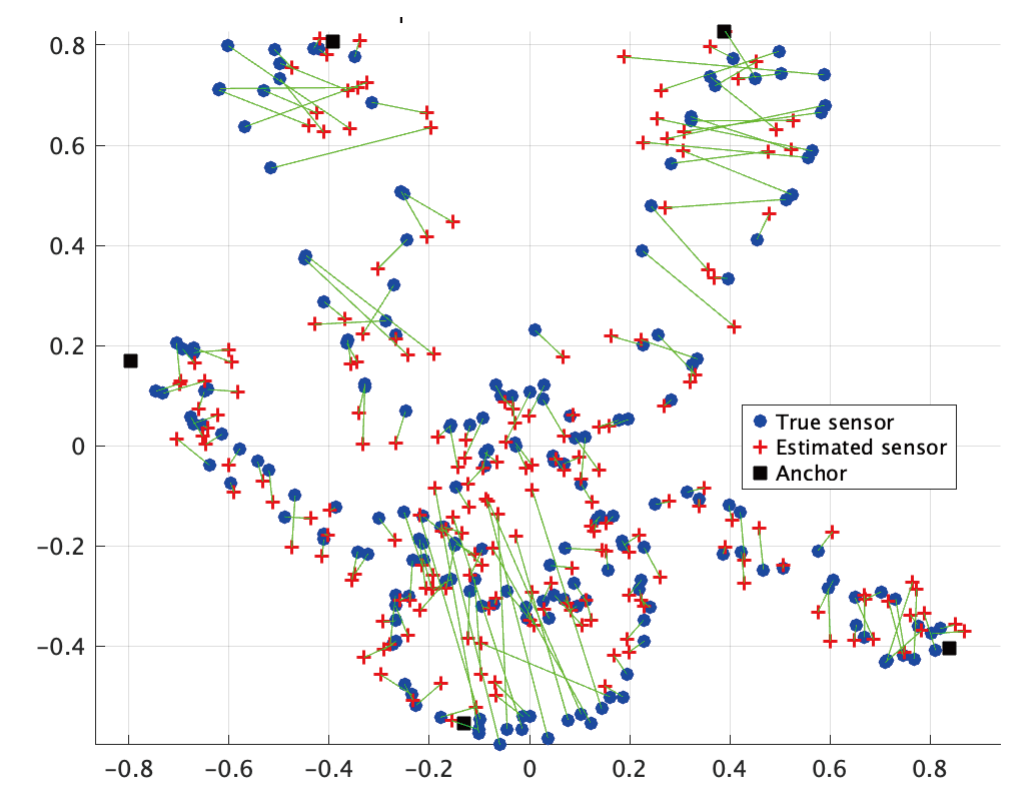}}
    \subfloat{\includegraphics[width = .2 \linewidth]{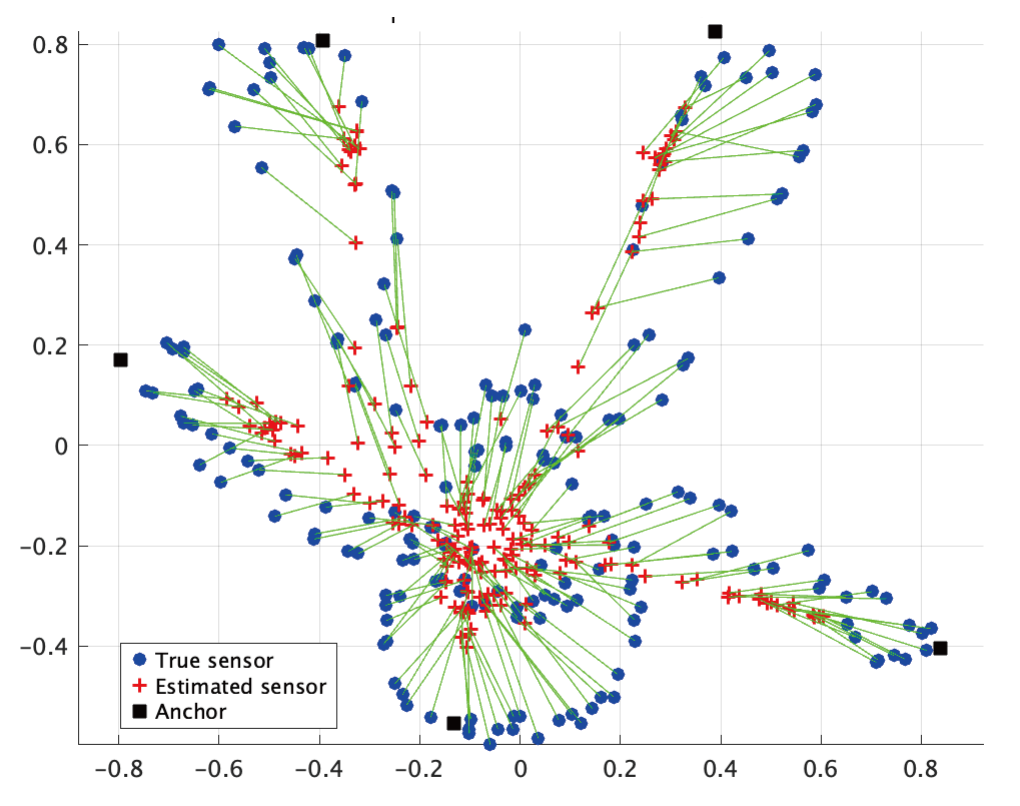}}
    \subfloat{\includegraphics[width = .2 \linewidth]{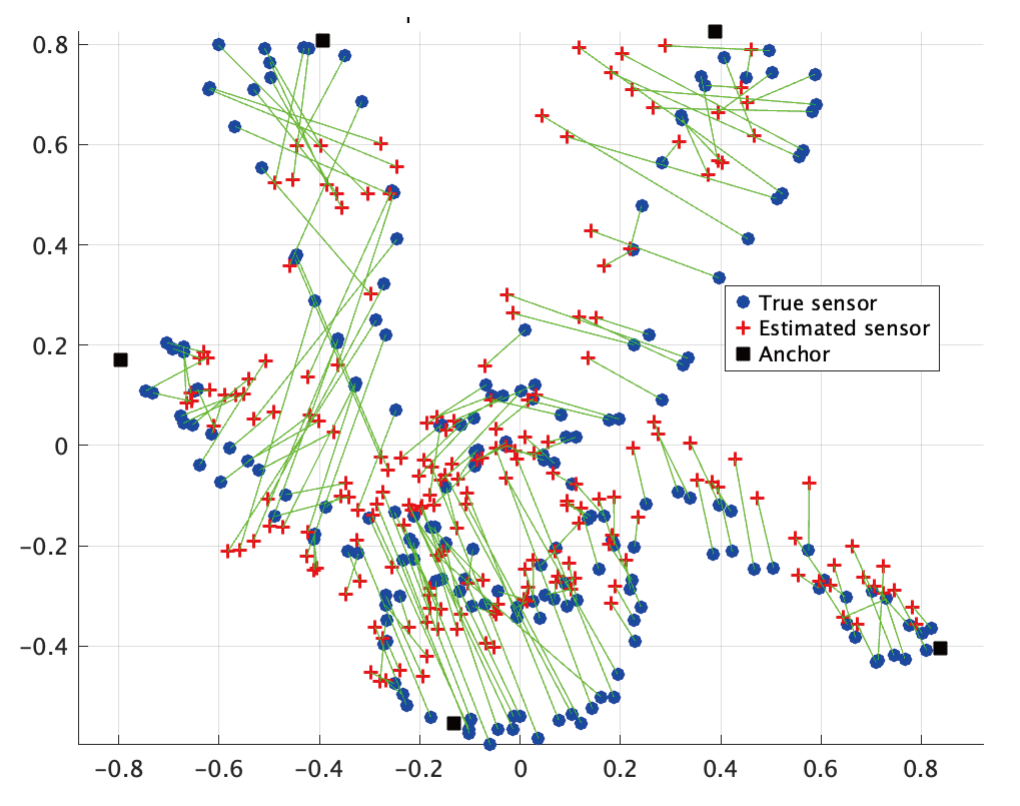}}
    \subfloat{\includegraphics[width = .2\linewidth]{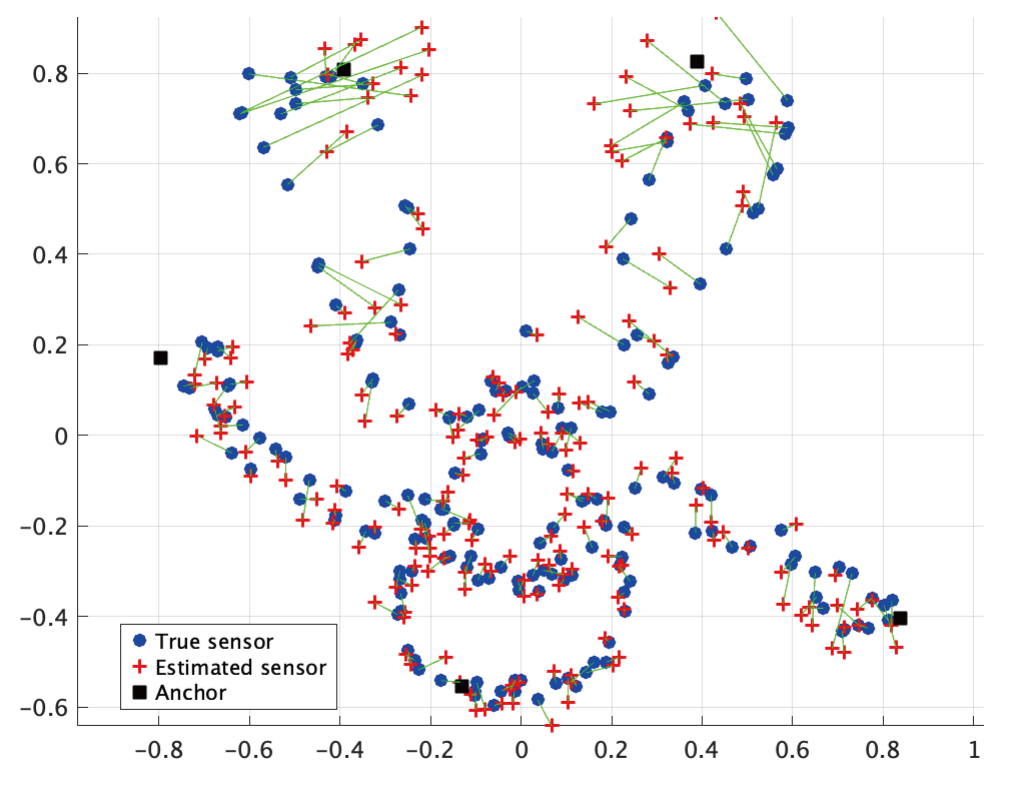}}\\\vspace{-0.18in}

    \setcounter{subfigure}{0}
    \subfloat[Original]{\includegraphics[width = .2 \linewidth]{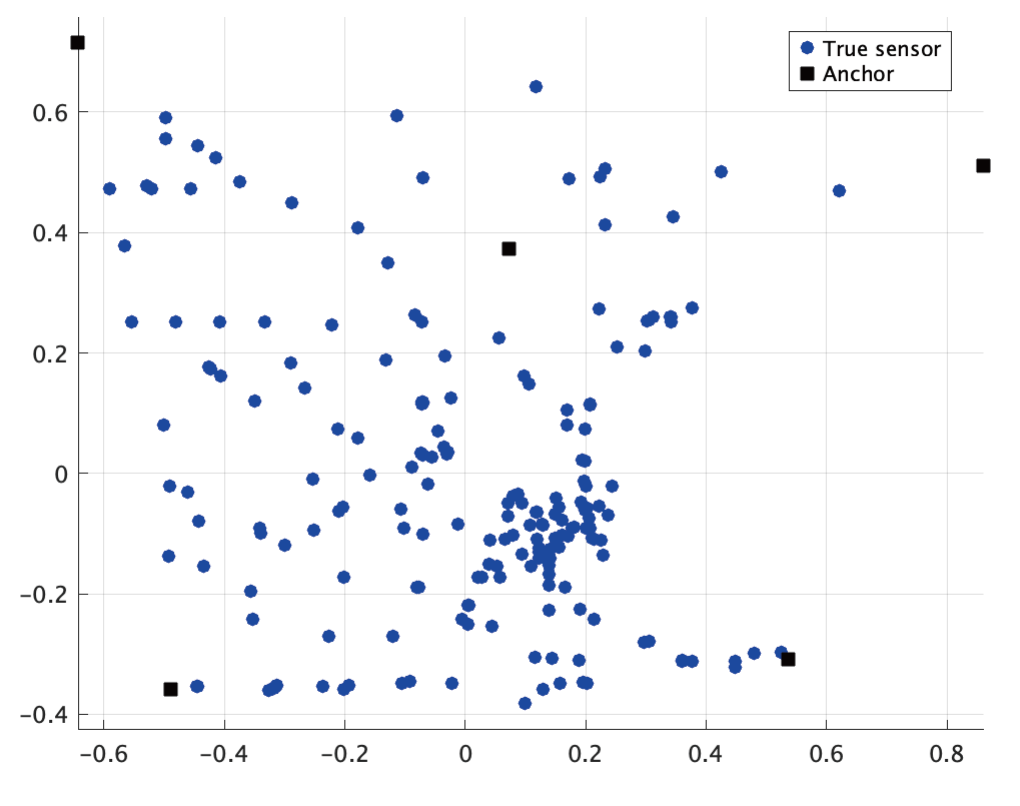}}
    \subfloat[SNLC]{\includegraphics[width = .2 \linewidth]{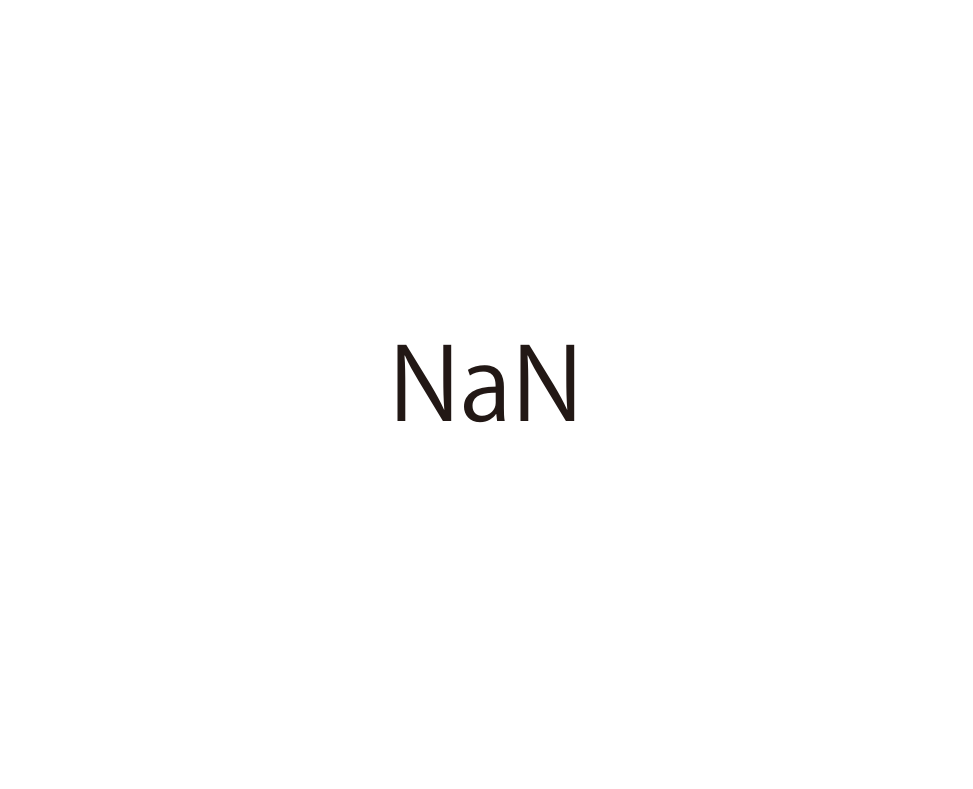}}
    \subfloat[SNLDR]{\includegraphics[width = .2\linewidth]{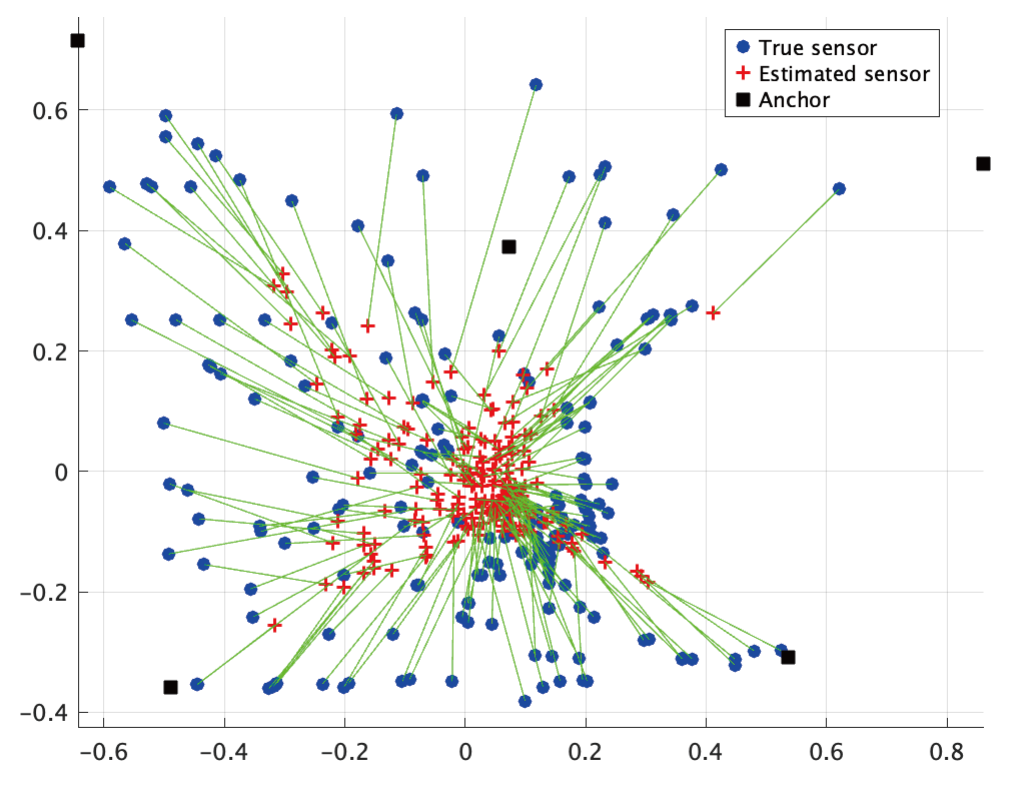}}
    \subfloat[PREEEDM]{\includegraphics[width = .2\linewidth]{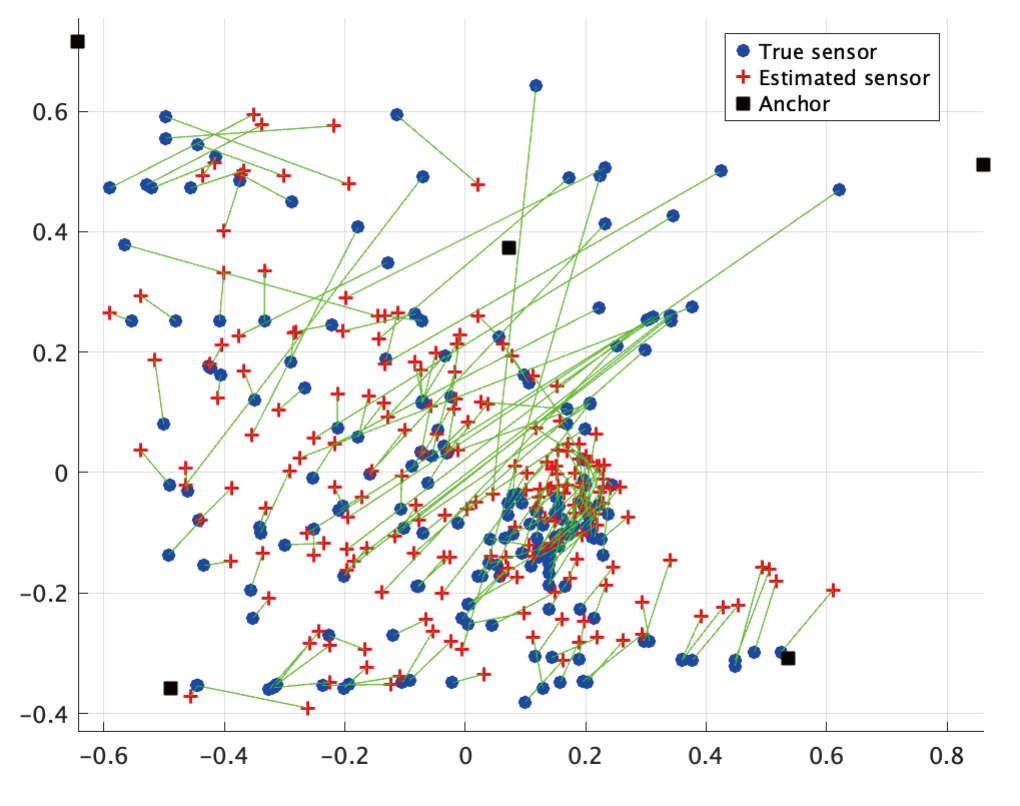}}
    \subfloat[LAPUTA]{\includegraphics[width = .2\linewidth]{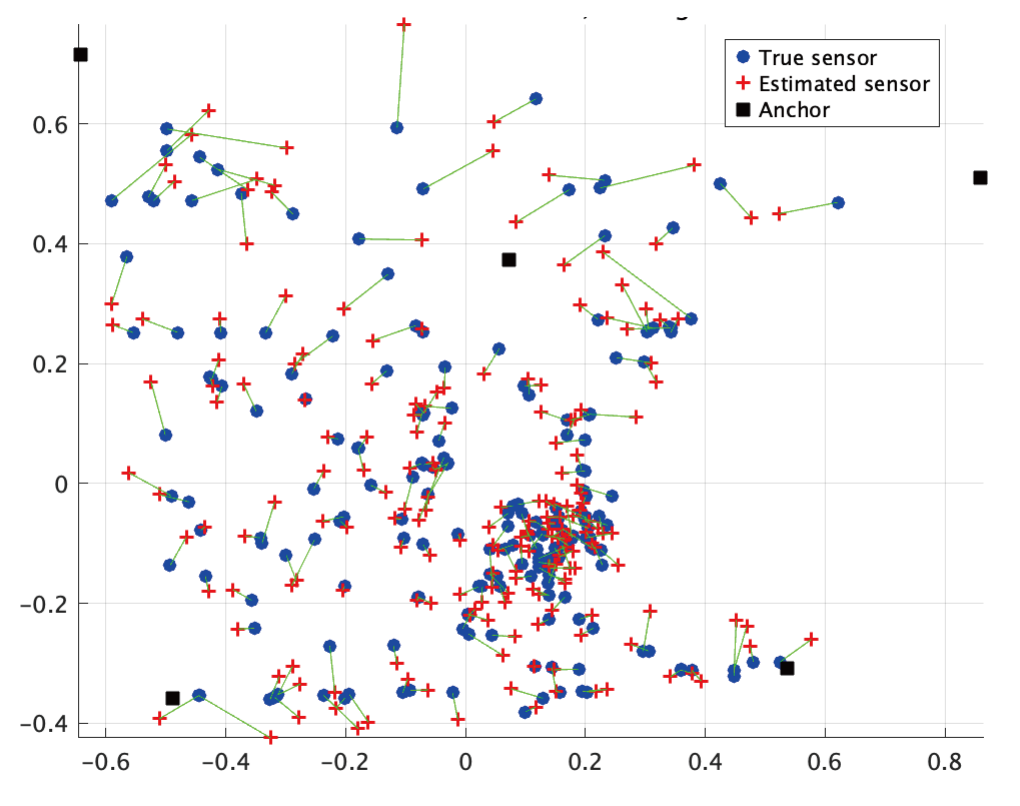}}
    \caption{Localization results for Sheeta with $(\sigma,\pi)=(0.5,0.3)$ (top) and Minnesota with $(\sigma,\pi)=(0.5,0.5)$ (bottom), where $N=195$ and $K=5$. (a) original, and (b)--(e) estimated sensor locations. Blue, red, and black points denote true sensors, estimates, and anchors, respectively; green lines show localization errors.}
    \label{fig:real_denoise_result}
\end{figure*}

\begin{table*}[t]
\centering
\caption{Ablation study on the \texttt{Random} setting. ``Proposed'' indicates the module used in the full LAPUTA pipeline, otherwise the corresponding SNLC module is substituted.}
\label{tab:ablation}
\begin{tabular}{l||cccc}\hline
\multirow{2}{*}{Variant} & \multicolumn{4}{c}{Module} \\\cline{2-5}
 & Partitioning & Localization & Registration & Refinement  \\\hline\hline
LAPUTA                                 & Proposed & Proposed & Proposed & \checkmark  \\
\quad w/ SNLC Partitioning and Registration                     & SNLC     & Proposed &  SNLC &\checkmark  \\
\quad w/ SNLC Partitioning   & SNLC     & Proposed      & Proposed &\checkmark  \\
\quad w/ SNLC Registration                          & Proposed & Proposed          & SNLC & \checkmark  \\\hline
\quad w/o Refinement                          & Proposed & Proposed          &Proposed & -- \\\hline
\end{tabular}
\end{table*}
\begin{table*}[t]
\centering
\caption{RMSEs of the estimated sensor locations.
Bold and underlined values denote the best and second-best results among the four main methods. NaN indicates failure in at least one run.}
\begin{tabular}{c|c||ccc||ccc}
\hline
\multirow{2}{*}{Network} & \multirow{2}{*}{Method}
& \multicolumn{3}{c||}{$\sigma = 0.3$}
& \multicolumn{3}{c}{$\sigma = 0.5$} \\ \cline{3-8}
& & \multicolumn{1}{c|}{$\pi=0.1$}
  & \multicolumn{1}{c|}{$\pi=0.3$}
  & $\pi=0.5$
  & \multicolumn{1}{c|}{$\pi=0.1$}
  & \multicolumn{1}{c|}{$\pi=0.3$}
  & $\pi=0.5$ \\ \hline\hline
\multirow{7}{*}{\texttt{Random}}
& LAPUTA
& \textbf{0.0221} & \textbf{0.0260} & \textbf{0.0318}
& \textbf{0.0373} & \textbf{0.0448} & \textbf{0.0559} \\
& SNLC
& \underline{0.0230} & \textbf{0.0260} & \underline{0.0398}
& \underline{0.0415} & \underline{0.0614} & \underline{0.1000} \\
& SNLDR
& 0.1690 & 0.1740 & 0.1830
& 0.2230 & 0.2280 & 0.2340 \\
& PREEEDM
& 0.2030 & 0.2250 & 0.0922
& 0.2800 & 0.3150 & 0.2340 \\ \cline{2-8}
&LAPUTA w/ SNLC Partitioning and Registration
& 0.0229 & 0.0261 & 0.0507
& 0.0398 & 0.0594 & 0.1118 \\
&LAPUTA w/ SNLC Partitioning
& 0.0221 & 0.0260 & 0.0635
& 0.0390 & 0.0981 & 0.1400 \\
& LAPUTA w/ SNLC Registration
& 0.0221 & 0.0260 & 0.0319
& 0.0373 & 0.0447 & 0.0677 \\
& LAPUTA w/o Refinement
& 0.0260 & 0.0343 & 0.0692
& 0.0485 & 0.0702 & 0.1102 \\\hline\hline
\multirow{5}{*}{\texttt{Sheeta}}
& LAPUTA
& \textbf{0.0807} & \textbf{0.0857} & \textbf{0.0894}
& \underline{0.0985} & \textbf{0.1020} & \textbf{0.1110} \\
& SNLC
& \underline{0.1050} & \underline{0.0876} & \texttt{NaN}
& \textbf{0.0967} & \underline{0.1130} & \texttt{NaN} \\
& SNLDR
& 0.1460 & 0.1530 & 0.1600
& 0.1950 & 0.1980 & \underline{0.2060} \\
& PREEEDM
& 0.1450 & 0.0891 & \underline{0.1110}
& 0.2630 & 0.2330 & 0.2760 \\\cline{2-8}
& LAPUTA w/o Refinement
& 0.1310 & 0.1470 & 0.1460
& 0.1450 & 0.1570 & 0.1740 \\\hline\hline
\multirow{5}{*}{\texttt{Minnesota}}
& LAPUTA
& \textbf{0.0243} & \textbf{0.0296} & \textbf{0.0386}
& \textbf{0.0403} & \textbf{0.0552} & \textbf{0.0626} \\
& SNLC
& \texttt{NaN} & \texttt{NaN} & \texttt{NaN}
& \texttt{NaN} & \texttt{NaN} & \texttt{NaN} \\
& SNLDR
& \underline{0.1610} & \underline{0.1630} & \underline{0.1710}
& \underline{0.2190} & \underline{0.2220} & \underline{0.2290} \\
& PREEEDM
& 0.1830 & 0.2010 & \texttt{NaN}
& 0.2760 & 0.2530 & \texttt{NaN} \\ \cline{2-8}
& LAPUTA w/o Refinement
& 0.0274 & 0.0396 & 0.0562
& 0.0466 & 0.0657 & 0.0855 \\\hline
\end{tabular}
\label{tab:snl_rmse}
\end{table*}

\section{Computational Complexity}
\label{subsec:complexity}
Table~\ref{tab:complexity} summarizes the dominant computational complexities, where $T_{\mathrm{loc}}$, $T_{\mathrm{reg}}$, and $T_{\mathrm{ref}}$ denote the iteration counts. LAPUTA and SNLC share the same patch-wise structure; LAPUTA adds the factor $T_{\mathrm{loc}}$ because it iteratively restores each local EDM rather than applying a single embedding. SNLDR has the lowest order, $O(Td(|\mathcal{E}{ss}|+|\mathcal{E}{sa}|))$, whereas PREEEDM operates on an $N\times N$ EDM at $O(TdN^2)$. Thus, LAPUTA trades additional localization cost for robustness to noise and missing measurements.

\section{SNL Experiments}\label{sec:experiments}

In this section, we evaluate LAPUTA on synthetic and real-world network-derived datasets and compare it with existing SNL methods.

\noindent
\textbf{Setup:}
We use two synthetic sensor networks, \texttt{Random} and \texttt{Sheeta}, and the Minnesota road-network~\cite{perraudin2014gspbox}.
Each dataset contains $N=195$ sensor nodes.

For \texttt{Random}, sensor coordinates are independently and uniformly distributed in $[-0.5,0.5]\times[-0.5,0.5]$. To evaluate performance on a spatially structured layout rather than the random one, we also use \texttt{Sheeta}\footnote{We use the image provided on the Studio Ghibli website (\url{https://www.ghibli.jp/works/laputa}).}.
For these synthetic datasets, the communication graph is constructed using the distance threshold $r=0.4$.

For \texttt{Minnesota}, we use node coordinates distributed over $[-0.4,0.6]\times[-0.6,0.8]$ and construct the communication graph using the distance threshold $r=0.45$. For all datasets, the number of anchor nodes is set to $K=5$, and the anchors are selected by min--max sampling~\cite{eldarFarthestPointStrategy1997}.

We consider the following six combinations of noise levels and missing ratios:
\[(\sigma,\pi)\in
\left\{
\begin{aligned}
&(0.3,0.1),\ (0.3,0.3),\ (0.3,0.5),\\
&(0.5,0.1),\ (0.5,0.3),\ (0.5,0.5)
\end{aligned}
\right\},\]
where $\sigma$ is the standard deviation of noise and $\pi$ is the missing ratio. For each communication edge, the corresponding range measurement is independently removed with probability $\pi$. Gaussian noise with standard deviation $\sigma$ is added to each retained sensor--sensor or sensor--anchor EDM entry, while anchor--anchor entries remain noise-free.

We compare LAPUTA with the following three SNL methods:
\begin{itemize}
\item SNLC~\cite{sanyalRegistrationbasedApproachSensor2017}: a patch-wise SNL method based on patch localization and registration without an explicit rank constraint in its objective.
\item SNLDR~\cite{soaresSimpleFastConvex2015}: a global SNL method based on convex relaxation.
\item PREEEDM~\cite{zhouRobustEuclideanEmbedding2020}: a global EDM completion and denoising method that exploits the rank structure of EDMs through the conditionally positive semidefinite cone.
\end{itemize}

For the patch-wise methods, including LAPUTA, we apply the same refinement method proposed in~\cite{biswasSemidefiniteProgrammingBased2006}. We fix the LAPUTA parameters to $\mu=1$, $\tau_1=10^{-3}$, $\tau_2=10^{-2}$, and $\rho=10^{-2}$ for all experiments. The maximum iteration numbers for local restoration, registration, and final refinement are set to 500, with stopping tolerances of $10^{-7}$, $10^{-6}$, and $10^{-5}$, respectively. The parameters of the existing methods are set according to their original papers.

We also conduct ablation studies summarized in Table~\ref{tab:ablation}. LAPUTA w/ SNLC Partitioning and Registration uses the partitioning and registration modules of SNLC while retaining the proposed localization module. 
LAPUTA w/ SNLC Partitioning replaces only the partitioning module with that of SNLC.
LAPUTA w/ SNLC Registration replaces only the proposed rank-aware registration with that of SNLC, whereas LAPUTA w/o Refinement omits the final refinement.

We report the RMSE of the estimated sensor coordinates averaged over 10 independent runs.

\noindent
\textbf{Results:}
Figure~\ref{fig:real_denoise_result} visualizes the localization results, and Table~\ref{tab:snl_rmse} summarizes the average RMSEs. Overall, LAPUTA achieves the best performance in most settings and remains stable across different noise levels and missing ratios.

For \texttt{Random} and \texttt{Sheeta}, LAPUTA slightly outperforms SNLC when $\sigma$ and $\pi$ are small.
As $\sigma$ and $\pi$ increase, however, SNLC degrades or returns \texttt{NaN}, whereas LAPUTA remains stable. These results indicate that LAPUTA extends patch-wise SNL to settings with missing intra-patch range measurements. The proposed local EDM restoration allows the patch-wise pipeline to remain stable even when conventional patch localization becomes inaccurate or fails to return valid coordinates.

The ablation results in Table~\ref{tab:snl_rmse} further clarify the effect of the proposed module combinations. 

On \texttt{Random}, using the corresponding SNLC modules for both partitioning and registration, or for partitioning alone, degrades performance, particularly under high noise levels and missing ratios.
Replacing only registration has little effect under mild degradation but increases the RMSE in the most difficult setting $(\sigma,\pi) = (0.5,0.5)$, indicating that the proposed rank-aware registration mainly improves robustness under severe degradation. Omitting the final refinement also increases the RMSE across all datasets.

For \texttt{Minnesota}, LAPUTA outperforms the other methods in all settings and remains robust even in the severe case $(\sigma,\pi)=(0.5,0.5)$, where SNLC fails and SNLDR and PREEEDM produce large localization errors. SNLC requires sufficiently complete and reliable local EDMs and can fail when missing range measurements make intra-patch distances incomplete. PREEEDM relies on shortest-path completion, which becomes unreliable for disconnected or severely corrupted graphs. SNLDR returns estimates in all settings but does not explicitly reconstruct the missing EDM entries and therefore produces geometrically distorted coordinates under severe missing ratios. In contrast, LAPUTA remains stable by explicitly restoring incomplete local EDMs within connectivity-based patches.

\section{Conclusion}
We proposed LAPUTA, a patch-wise SNL method for noisy and incomplete WSN measurements. It constructs patches from binary connectivity and restores their incomplete local EDMs before coordinate estimation. This enables patch-wise localization when accurate distances are missing within individual patches. TNNR exploits the known embedding dimension in local EDM restoration and rank-aware registration. The experimental results showed that LAPUTA remains accurate and stable under severe noise and missing measurements.

\bibliographystyle{IEEEtran}
\bibliography{Eusipco_sensor}

\end{document}